\documentclass[aps,prl,showpacs,preprintnumbers,onecolumn,twocolumn,nofootinbib,superscriptaddress]{revtex4-1}

\usepackage{graphicx}
\usepackage{dcolumn}
\usepackage{bm}
\usepackage{bbm}

\usepackage{graphicx}
\usepackage{comment} 
\usepackage{color}
\usepackage{mathtools}
\usepackage{amsmath}
\usepackage{amssymb}
\usepackage{amsfonts}
\usepackage{empheq}
\usepackage{bbm}
\usepackage{MnSymbol}
\usepackage[dvipsnames]{xcolor}
\usepackage[normalem]{ulem}

\newcommand{\CC}{\mathcal C}

\usepackage[colorlinks]{hyperref}
\AtBeginDocument{%
  \hypersetup{
    citecolor=Magenta,
    linkcolor=Red,   
    urlcolor=Black}}

\makeatletter
\renewcommand\paragraph{\@startsection{paragraph}{4}{\z@}%
    {1.5ex \@plus1ex \@minus.2ex}%
    {-1em}%
    {\normalfont\normalsize\bfseries}}
\makeatother

\begin{document}

\title{Tokenization Renormalization Group}

\author{Roberto Avalos}
\email{roberto.avalos@emory.edu}

\author{Tankut Can}
\email{tcan@emory.edu}

\affiliation{Department of Physics, Emory University, Atlanta, GA}

\date{\today}
\begin{abstract}
Byte-pair encoding (BPE) is a lossless compression algorithm used to replace sequences of symbols, like character strings that spell out English sentences, with shorter sequences of multi-symbol ``tokens", like words or subwords. In its encoding phase, BPE works by recursively merging the most frequently appearing adjacent token pair, or bigram, and replacing all instances of that bigram with a new token which is a concatenation of the bigram tokens.  We formulate BPE as a renormalization group (RG) flow, with a running cutoff given by the maximal bigram frequency, and use this formalism to study the flow of the frequency distribution of single tokens (unigrams) and bigrams under BPE. We use a Markovian approximation along with typicality arguments to close the set of BPE-RG equations, and solve them via numerical integration, showing agreement with exact BPE applied to sequences generated by a diverse set of sources, including English. Finally, we show that BPE produces scaling behavior in the unigram and bigram distributions, independent of the source sequence, with universal scaling exponents.

\end{abstract}

\maketitle
Most modern language models do not process text at the character level. Rather, they first encode text into a sequence of integers, each of which maps to a multi-character string. These multi-character strings labeled by an integer are known as {\bf tokens}. For example, the word ``corrupt" contains seven characters, but is represented by a single token in most LLMs. Tokenization belongs to the class of dictionary-based techniques for lossless compression of a text, and many algorithms exist for both finding the appropriate token dictionary or vocabulary and using that vocabulary to encode a given corpus (see e.g. \cite{cover1991elements}). Byte-pair encoding (BPE) is the tokenization algorithm of choice in modern language modeling, mostly for its simplicity and empirical success. BPE was introduced for data compression in \cite{Gage1994} and brought into neural machine translation in \cite{Sennrich2016}, after which byte-level variants became
the default tokenizer for large language models (LLMs) \cite{Radford2019,KudoRichardson2018,Mielke2021}. BPE learns the token vocabulary from a training corpus by recursively merging high frequency token bigrams into new tokens, starting with the 256 byte-level encoding. By replacing all maximal bigram instances with the new token at each iteration, BPE decreases the encoding sequence length of the text. We make this more precise in the next section. After a prescribed number of iterations, the vocabulary is held fixed, and new corpora can be greedily converted to token sequences, or tokenized, using the merge sequence learned in the initial phase. 

However, tokens are not necessarily cognitive or linguistic units. While many tokens are indeed entire words, one regularly encounters tokenized sequences which present bizarre token clusterings that do not respect morpho-syntactic boundaries. For instance, a BPE-based tokenizer will represent the string ``corrupted" as two tokens ``[cor] [rupted]". This suggests that tokenization inserts some unnatural structure into a corpus (e.g. ``corrupted" is most meaningfully represented as of ``corrupt" + ``ed") \cite{BostromDurrett2020}. How much of the statistical structure of a tokenized corpus is due to the underlying syntax, semantics, and pragmatics, in other words to the real generative process producing the corpus (which is humans), and how much is an artifact of the tokenization algorithm used to encode that corpus? A better understanding of language modeling, and hence LLMs, will require a complete answer to this question of the statistical structure of tokenized datasets. This is the motivating question which we take first steps toward answering in this work.

In this paper, we focus on understanding how the single token (unigram) and bigram frequency distributions evolve under the application of BPE. By formulating BPE as an extremal renormalization group (RG), similar in spirit to strong disorder renormalization \cite{DasguptaMa1980,Fisher1992}, we are able to describe the effects of BPE as an RG flow of the joint unigram and bigram frequency distribution. Using this, we are able to analytically determine the scaling behavior of BPE in certain regimes, and show that universal scaling laws emerge which are independent of the data source. In answer to the question posed above, we propose that tokenized datasets largely inherit the shape of their frequency distribution from the compression algorithm itself.

We arrive at this result by a series of motivated approximations. In general, the BPE-RG flow equations are hierarchically coupled, connecting rates of low-order statistics to higher-order n-gram statistics. Motivated by the fact that under BPE, a source becomes asymptotically Markovian, we truncate the hierarchy at second order, and combined with a typicality assumption, find a single closed equation determining the RG flow of the joint unigram and bigram distribution. Numerically integrating the resulting flow equation for the token statistics gives very good agreement with exact BPE, with the advantage that it allows us to work in the well-sampled limit and avoid finite-corpus effects.

Our work focuses on characterizing the dynamics of the encoding phase of BPE, also known as the tokenization training phase \cite{phuong2022formal}. Previous work, seldom cited in the language modeling literature, studied the information theoretic properties of this encoding phase under the name non-sequential recursive pair substitution (NSRPS) \cite{EbelingJimenezMontano1980,JimenezMontano1984}. Particularly relevant for us, Ref.\cite{Grassberger2002} showed that NSRPS preserves Markovianity, and conjectured that repeated applications of NSRPS would converge to a Markovian token source. This conjecture was made precise and proved in Ref.\cite{BCG}, where it was shown that for ergodic sources drawn from a stationary measure, under repeated substitution the iterated measure becomes asymptotically Markov. This was followed by works exploring further properties of NSRPS applied to diverse data sources \cite{BenedettoCaglioti2010,BenedettoCagliotiLoreto2002,Calcagnile2010}. Previous works have also studied BPE from the perspective of optimization theory \cite{kozma2024theoretical}. Finally, our work provides theoretical grounding for prior empirical works which have argued that BPE drives corpus statistics toward Zipf's law \cite{he2025pre,berman2026path}. The present paper is a condensed version of a more detailed and expanded upcoming work \cite{avalosTBA}.

\paragraph{BPE algorithm and microscopic update rules}

The encoding phase of BPE starts with a text string, which is a sequence of symbols, and recursively compresses it by creating {\bf tokens} composed of multiple symbols. We assume each iteration of BPE creates a single token, and so starting from $V_{0}$ symbols, the total {\bf token vocabulary} $\mathcal{V}_{t}$ at iteration step $t$ will consist of $V_{t} = V_{0} + t$ tokens. The token vocabulary is a set equipped with a bijective map $s: [V_{t}] \to \mathcal{V}_{t}$, from the token index set $[V_{t}]:=\{1, 2, ..., V_{t}\}$ to the set of multi-symbol strings $\mathcal{V}_{t}$. For instance, the token dictionary used by GPT-2 has $s(10215) = {\rm ``cor"}$ and $s(31590) = {\rm ``rupted"}$ \cite{Radford2019}.

Since a token vocabulary includes all one-symbol strings, every text string can be encoded as a sequence of tokens. Let a text at step $t$ be encoded as the ordered $L_{t}$-tuple of token indices 
\begin{align}
    {\bf X}^{t} = (X_{1}^{t}, X_{2}^{t},....,X_{L_{t}}^{t}) \in [V_{t}]^{L_{t}}, 
\end{align}
For instance, the text string {\rm ``corrupt"} can be represented as $(10215, 31590)$. Define the n-gram count at step $t$ to be
\begin{align}
     N_{a_{1} a_{2}...a_{n}}(t) = \#\{k: X_{k+1}^{t} = a_{1}, ...., X_{k+n}^{t} = a_{n}\},
\end{align}
where $\quad a_{i} \in [V_{t}]$. In particular, the bigram count is $N_{ab}(t) $ and the unigram count is $N_{a}(t) $. One iteration of BPE proceeds in three parts: first, compute the most frequent bigram $(x,y)$, and the number of times $\Omega$ it appears in ${\bf X}^{t}$, 
\begin{align}
    (x_{t}, y_{t}) = {\rm arg}\max_{(a,b)} N_{ab}(t) \in [V_{t}]^{ 2}, \quad \hat{\Omega}_{t} = \max_{(a,b)} N_{ab}(t). 
\end{align}

Second, create a new token $s(z) = s(x)\Vert s(y)$ which is a concatenation of the tokens $x$ and $y$, with token index $z = V_{t} + 1$. Third, replace every occurrence of $(x,y)$ in the encoded text with $z$. For instance, if the initial string were ${\rm ``ababab"}$, initially encoded as $(1,2,1,2,1,2)$, one iteration of BPE creates the new token $s(3) = {\rm ``ab"}$, and updates the encoding to be $(3,3,3)$. In general, after one iteration, the encoded text sequence length will decrease $L_{t+1}  =  L_{t} - \hat{\Omega}_{t}$ while the vocabulary grows $V_{t+1} = V_{t} + 1$.

Under the typical case of $x_{t} \neq y_{t}$, the merge operation has the effect of changing the unigram counts:
\begin{align}
N_{x/y}(t+1) &=  N_{x/y}(t) - \hat{\Omega}_{t}, \quad N_{z}(t+1) = \hat{\Omega}_{t}, \label{eq:unigram}
%N_{y}(t+1)  & = N_{y}(t) - \hat{\Omega}_{t},\label{eq:unigram_y}\\
\end{align}
while leaving all other counts unchanged. Merging two tokens will also renormalize the bigram counts in the new sequence. The dominant contribution comes from bigrams that involve only one of the merged tokens:
\begin{align}
N_{ax}(t+1)&= N_{ax}(t) - N_{axy}(t),\label{eq:bg_left}\\
 N_{ya}(t+1) &= N_{ya}(t) - N_{xya}(t), \label{eq:bg_right}
\end{align}
for $a \ne x,y$.  In addition, we must account for the statistics of the new token $z$:
\begin{align}
N_{az}(t+1) = N_{axy}(t), \quad N_{za}(t+1)= N_{xya}(t).\label{eq:bg_z}
\end{align}
Finally, the $(x,y)$ bigram is removed from the text so $N_{xy}(t+1) = 0$. Other elements of the bigram matrix transform idiosyncratically. Since these are subleading contributions to the RG flow, we leave them to Table \eqref{table:xyz} in the appendix. Eqs. \eqref{eq:bg_left}-\eqref{eq:bg_z} show that bigram statistics is updated by the statistics of trigrams (and it turns out also 4-grams). The difficulty introduced by this exact hierarchy appears intractable, so we make a simplifying assumption motivated by a theorem of Grassberger \cite{Grassberger2002} (see also \cite{BenedettoCaglioti2010}) which states that one iteration of BPE maps one-step Markov processes to one-step Markov processes. This means that if the initial sequence ${\bf X}^{t}$ is generated by a one-step Markov process, then ${\bf X}^{t+1}$ will also be described by such a process. Note that this is the simplest type of process which is left invariant by BPE. Higher-order Markov processes also remain higher-order, or possibly simplified, and random i.i.d sequences {\it become} one-step Markov after application of BPE. Furthermore, it was shown in \cite{Grassberger2002,BCG} that for ergodic initial sources ${\bf X}^{0}$, BPE will asymptotically produce a one-step Markov process.

\paragraph{Markov Assumption and Matrix BPE}
On a single finite text, there will be finite-size sample noise in the n-gram counts, that make it difficult to connect the n-gram counts to the underlying generative process. To avoid this, we make the {\bf well-sampled assumption} that lets us replace the fluctuating counts with their expected value. Technically, this will be satisfied for infinitely long texts generated by an ergodic process. Next we make the {\bf Markov assumption} in order to truncate the statistical hierarchy of n-gram contributions. In the spirit of hierarchy truncation in kinetic theory, we assume the stochastic process at time $t$ is described by a one-step Markov process. Using the fact that BPE preserves the one-step Markovian property, we reduce the necessary data in our problem to only the unigram counts $N_{a}(t)$ and the bigram counts $N_{ab}(t)$. Furthermore, since $N_{a} \approx \sum_{b} N_{ab}$ (neglecting edge effects), really all of the data is contained in the bigram count matrix. Furthermore, all of the BPE rules for bigrams involve exactly only entries in the bigram matrix. Therefore, in this well-sampled and ergodic limit, the Markov assumption allows us to discard the initial string and apply what we call {\bf matrix BPE}, in which we update only the bigram matrix at every step. The final step to make this consistent is to use relative frequencies instead of absolute counts, 
\begin{align}
n_{a} = \frac{N_{a}}{L_{0}}, \quad n_{ab} = \frac{N_{ab}}{L_{0}} , \quad \Omega = \frac{\hat{\Omega}}{L_{0}},
\end{align}
where $L_{0}$ is a reference length which we take to be the initial text sequence length. We are formally considering the limit $L_{0} \to \infty$ to ensure that the stochastic process is well-sampled. This is the setting we consider in the rest of the paper.

\begin{figure}[!ht]
\centering
\includegraphics[width=\linewidth]{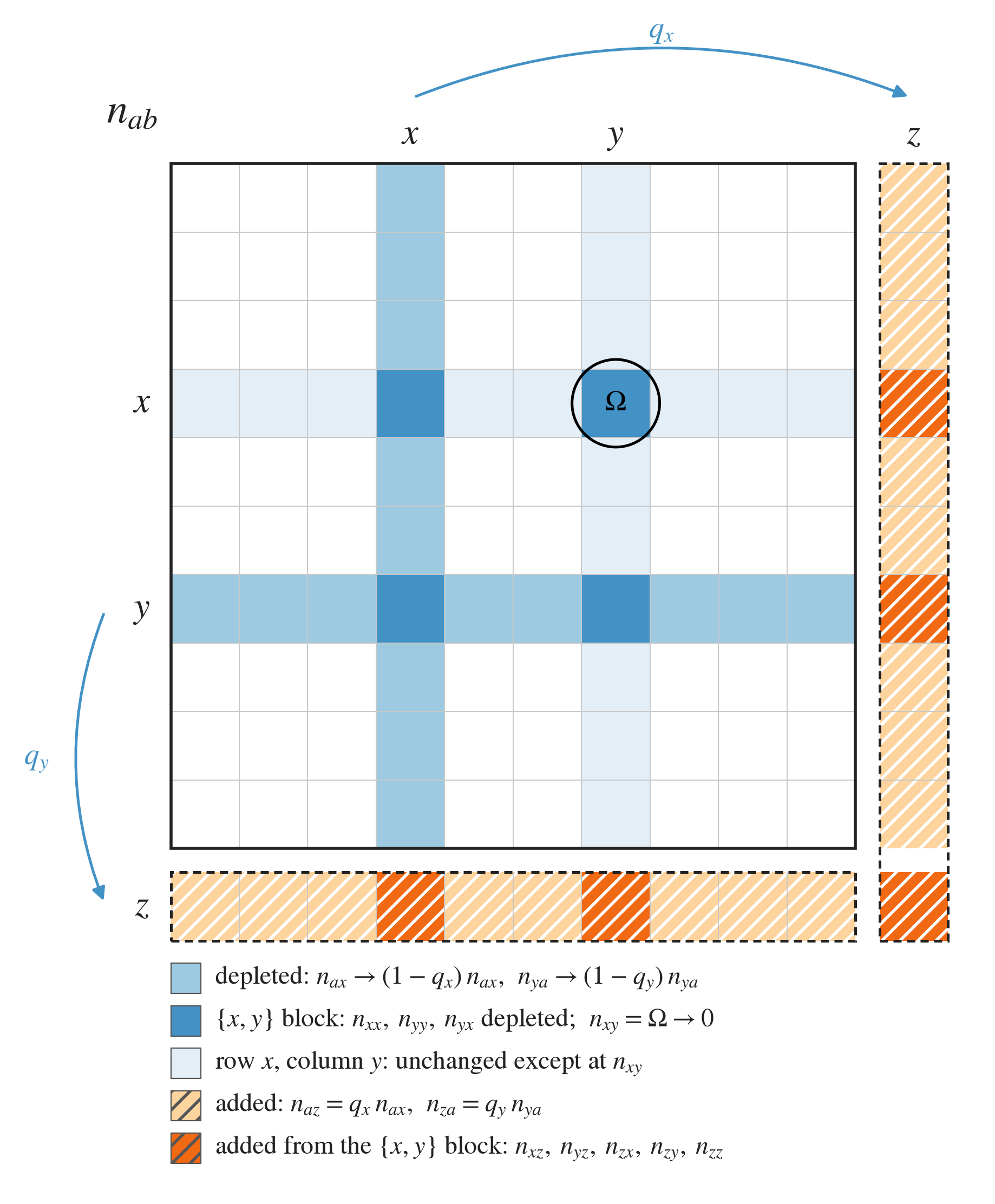}
\vspace{-25pt} 
\caption{Any given update of BPE changes a single column and row of $n_{ab}$, and adds a new column and row.  }
\label{fig:bpe-matrix}
\end{figure}

The largest change to the bigram matrix comes from the following column and row updates (see Fig.\eqref{fig:bpe-matrix}) \eqref{eq:bg_left}-\eqref{eq:bg_z}, which become under the Markov assumption
\begin{align}
 n_{a x}(t+1) &   = \left(1 - q_{x}(t)\right) n_{ax}(t),\label{eq:bpe_ax}\\
 n_{az}(t+1) &=   q_{x}(t) n_{ax}(t), \label{eq:bpe_az}\\ 
n_{ya}(t+1) &  = \left(1 - q_{y}(t)\right) n_{ya}(t) ,\label{eq:bpe_ya}\\
 n_{za}(t+1)  &= q_{y}(t) n_{ya}(t), \label{eq:bpe_za}
\end{align}
where $q_{i}(t) = \Omega_{t}/n_{i}(t)$. The closure at the level of bigrams happens for all of the BPE rules, including the idiosyncratic updates appearing at the intersection squares of Fig.\eqref{fig:bpe-matrix} (see Table \eqref{table:xyz}). The matrix structure of the BPE updates are illustrated in Fig.\eqref{fig:bpe-matrix}, and given in more detail in the appendix. 

\paragraph{Distribution Functions}
The RG flow equation will be written in terms of a joint frequency histogram 
\begin{align}
\hat{\mathcal{C}}_{t}(u,v,m) = \sum_{a,b\in\mathcal{V}_{t}} \delta(u - n_{a}) \delta(v - n_{b}) \delta(m - n_{ab}),\label{eq:C}
\end{align}
where  $n_{a}, n_{b}, n_{ab}$ in the delta functions all have algorithm time as an argument. Every bigram has a left-right pair. The joint histogram counts the number of token pairs whose bigram count is $m$, whose left-member has count $u$, and whose right-member has count $v$.  Marginalizing will produce unigram $\hat{c}_{1}$ and bigram $\hat{c}_{2}$ histograms

\begin{align}
\hat{c}_{1}(u; t) &= \frac{1}{V_{t}}\int dm dv\,\hat{\mathcal{C}}_{t}(u, v, m),\label{eq:def_unigram}\\
\hat{c}_{2}(m; t) & = \int du dv\, \hat{\mathcal{C}}_{t}(u, v, m), \label{eq:def_bigram}
\end{align}
with the useful sum rules for the compression rate:
\begin{align}
R_{t}= \frac{L_{t}}{L_{0}} =  \int dn \, n \, \hat{c}_{1}(n; t).
\end{align}

\paragraph{Exact Conservation of  Entropy}
The entropy $H$ of a one-step Markov process scales linearly with the sequence length $L$, since the probability of a sequence $a_{1}... a_{L}$ can be decomposed using the transition law $P(a_{L}|a_{L-1})...P(a_{2}|a_{1}) P(a_{1})$. Using this, it is simple to show that for large $L$, 
\begin{align}
H(L) & \approx  L  h ,
\end{align}
where we define the {\bf one-step  entropy rate} $h = H(2) - H(1)$ 
\begin{align}
h = -\sum_{a,b} P(a,b) \log P(b \mid a).\label{eq:entropy_def}
\end{align}
For processes with long-range correlations, one can still define this one-step entropy rate, though it will not necessarily correspond to the true entropy rate given by the asymptotic equipartition theorem via $ h = \lim_{L\to \infty} H(L)/L$ \cite{cover1991elements}. Every step of BPE will produce a new one-step Markov process with different symbols. However, it is possible to show that the exact rules for matrix BPE imply $H(L)$ is conserved under BPE \cite{avalosTBA}. Given the initial length $L_{0}$ entropy rate of the source $h_{0}$, we have for all times
\begin{align}
L_{t} h_{t} = L_{0}h_{0}, \label{eq:conservation_law}
\end{align}
where $h_{t}$ is the entropy rate of the Markov process produced by BPE with $V_{t}$ tokens. This conservation law can be rephrased as $h_{t} = h_{0}/R_{t}$, which expresses the familiar tradeoff between compression $R_{t}$ and the entropy rate of the sequences: more compression (smaller $R_{t}$) requires packing more entropy into each token, thus increasing the entropy rate. Eq.\eqref{eq:conservation_law} is exact for Markov sources and holds asymptotically for general ergodic sources \cite{Grassberger2002,BCG}.

\paragraph{Bigram Cutoff Scaling Function}

Over the space of initial text sequences generated by a given stochastic process, the joint histogram defined in \eqref{eq:C} is a fluctuating quantity. We want to develop a renormalization group evolution of its mean value over a text corpora. Furthermore, the value of the cutoff $\Omega_{t}$ for a fixed $t$ will also be a fluctuating quantity over the initial data. However, since the BPE updates are a form of extremal renormalization, it is more natural to keep the cutoff as a clock, and absorb the algorithmic time dependence entirely into the cutoff clock. We therefore assume the joint histogram has a continuous limiting distribution
\begin{align}
\mathcal{C}(\sigma; \Omega_{t}) = \mathbb{E}\left[ \hat{\mathcal{C}}_{t}(\sigma)\right]_{{\bf X}^{0}} ,
\end{align}
where we have introduced $\sigma = (u,v,m)$ for the count frequency arguments, with $\sigma_{1} = u$, $\sigma_{2} = v$ and $\sigma_{3} = m$. Since $\Omega_{t}$ is a monotonically decreasing function of $t$, this is equivalent to time reparameterization. However, it has the advantage that we now tell time by a property of the distribution, the edge of its support. By using the cutoff to measure time, we are studying how the joint histogram $\mathcal{C}$ gets renormalized under a lowering of the cutoff, which is traditionally referred to as the renormalization group flow of the distribution. Such a distributional RG flow with a running cutoff is most familiar from studies in strong disorder renormalization in disordered spin-chains \cite{DasguptaMa1980,Fisher1992}, and later extended to a wide range of quantum and classical disordered systems \cite{igloi2018strong}. When we lower $\Omega \to \Omega - d\Omega$, we assume that a large number of merges will occur. The number of left/right token pairs $(x,y)$ which participate will be given by $d\Omega d\tilde{\rho}$, where

\begin{align}
d\tilde{\rho}(n_{x}, n_{y}) = dn_{x} dn_{y}  \mathcal{C}(n_{x}, n_{y}, \Omega; \Omega),  \label{eq:drho}
\end{align}
and we denote $\tilde{\rho}(\Omega) = \int d \tilde{\rho}(a,b) da db$. Using these objects, we get an RG flow for the joint histogram:

\begin{align}
\frac{\partial \mathcal{C}(\sigma ; \Omega)}{\partial \Omega} = - \int  d \tilde\rho(n_{x}, n_{y}) \mathcal{K}(\sigma \mid n_{x}, n_{y},  \Omega).
\end{align}

It is possible to write down the collision kernel $\mathcal{K}$ accounting for the exact BPE update rules, but the result will not be a closed flow equation unless we make a further assumption.

\paragraph{Typicality Closure Assumption}
The exact RG flow under the Markov assumption is not closed due to certain distributions describing merged tokens (see \eqref{eq:Iax}). To close the RG flow, we assume that the observed pair $(\hat{n}_{a}, \hat{n}_{ax})$ for $a \notin\{x,y\}$ are random samples from the joint histogram 
\begin{align}
(\hat{n}_{a}, \hat{n}_{ax}) \sim \mathcal{C}(n_{a}, n_{x}, n_{ax})/\hat{c}_{1}(n_{x}), \label{eq:typical1}
\end{align}
and similarly for $(\hat{n}_{a}, \hat{n}_{ya})$. However, since the column $\hat{n}_{xa}$ includes the extremal value $\Omega$, we assume instead
\begin{align}
(\hat{n}_{a}, \hat{n}_{xa}) \sim \frac{1}{1 - q_{x}}\mathcal{C}\left(n_{a}, n_{x}, \frac{n_{xa}}{1 - q_{x}}\right)/\hat{c}_{1}(n_{x}), \label{eq:typical2}
\end{align}
and similarly for $(\hat{n}_{a}, \hat{n}_{ay})$. Further justification is given in the appendix. However, we note here that numerically we do not see any difference between using these two different distributions, and just assuming \eqref{eq:typical1} for every column, even those with extremal values. Note that the RHS in \eqref{eq:typical1} and \eqref{eq:typical2} only depends on the unigram counts, and does not encode any information that one of the token types is involved in a merge operation. By making this assumption, we are assuming that the data $(n_{a}, n_{ax})$ when $x$ is involved in a merge, is identically distributed to $(n_{a}, n_{a q})$, when conditioned on $n_{q} = n_{x}$. Another way to say this is that the column for the selected left-edge $x$ is no different from any other column with the same column sum. We expect the typicality assumption will hold when the tokens that are merged $(x,y)$ have not participated in many previous merges. 

\paragraph{BPE-RG flow equation}

Two direct consequences of the BPE update rules is that there will be a delta functional source at $m = 0$ (each merge destroys {\it at least} one bigram forever), and that the distribution will have finite support up to $m = \Omega$. Therefore, we decompose the joint histogram into a boundary layer $\mathcal{C}_{0}$ and a bulk $\mathcal{C}_{b}$,
\begin{align}
\mathcal{C}(u,v,m) = \mathcal{C}_{0}(u,v) \delta(m) + \mathcal{C}_{b}(u,v,m) \Theta(\Omega - m).
\end{align}
To write the equations succinctly, we need to introduce some helper functions.  Let
\begin{align}
\Lambda_{1}(u) \equiv  \int dv \frac{\mathcal{C}_{b}(u, v, \Omega)}{c_{1}(u)} , \label{eq:lambda1}\\
\Lambda_{2}(v) \equiv \int du \frac{\mathcal{C}_{b}(u,v, \Omega)}{c_{1}(v)},\label{eq:lambda2} 
\end{align}
and $\Lambda(u) = \Lambda_{1}(u) + \Lambda_{2}(u)$. Here $\mathcal{C}_{b}(u,v,\Omega) = \lim_{m \to \Omega^{-}} \mathcal{C}_{b}(u,v,m)$ is the limit from below. This quantity tells us the following: of all the tokens which occur with frequency $u$, $\Lambda_{1}(u)$ is the fraction which are merged within a shell around $\Omega$. In other words, $\Lambda_{1}(u)$ gives us the rate at which $u$ occurring tokens participate in a merge.  Next, we change variables $x = u/\Omega$, $y= v/\Omega$, $z= \log(\Omega/m)$ and $\Gamma = \log(1/\Omega)$, and define transformed  joint histograms:
\begin{align}
F(x,y,z;\Gamma)&=\Omega^3e^{-z}
                 \CC_{b}(\Omega x,\Omega y,\Omega e^{-z};\Omega),\label{eq:F_def}\\
F_0(x,y;\Gamma)&=\Omega^2\CC_0(\Omega x,\Omega y;\Omega),\label{eq:F0_def}
\end{align}

and merge participation rate functions:
\begin{align}
 \lambda_i(a;\Gamma)& =\Omega \Lambda_i(\Omega a;\Omega),  \quad \lambda(a) =\lambda_1(a)+\lambda_2(a).
\end{align}
The unigram distribution \eqref{eq:def_unigram} follows by marginalization (suppressing the $\Gamma$ argument of all distribution functions)

\begin{align}
f_{1}(x) = \frac{1}{V} \int dy dz F(x, y, z) + \frac{1}{V} \int dy F_{0}(x, y), \label{eq:unigram_tran}
\end{align}

whereas the bulk bigram distribution \eqref{eq:def_bigram} follows via

\begin{align}
f_{2}(z;\Gamma) = \int dx dy F(x, y, z;\Gamma). \label{eq:bigram_tran}
\end{align}
The boundary layer is sent to $z = \infty$, and only influences the overall normalization, relevant for numerical integration. 

The RG flow equation for the rescaled joint histogram then takes the form of two coupled equations. For the bulk histogram $0 < z < \infty$:

\begin{figure*}[ht!]

\includegraphics[width=1.\linewidth]{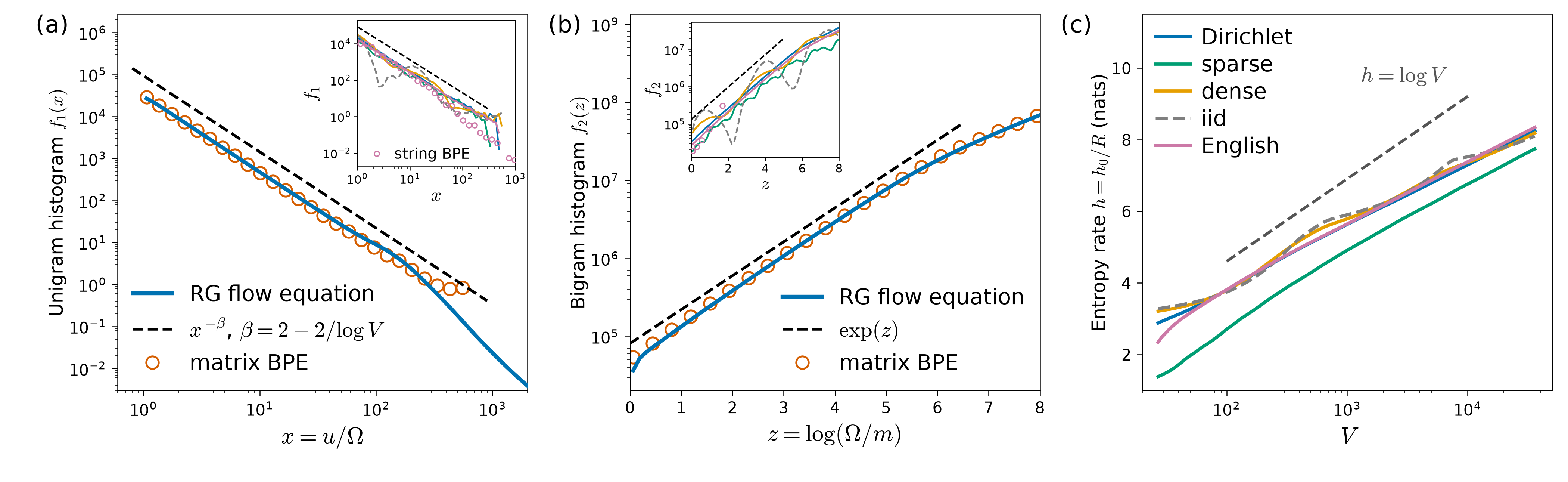}
\vspace{-20pt} 
  \caption{\label{fig:numerics} {Numerical tests of universal scaling} (a) Unigram distribution predicted numerically integrated RG flow equation (solid blue) compared to matrix BPE (orange cirlce) plotted at $\Gamma = 7$, for which the flow equation yields $V = 49,267$, and matrix BPE gives $V = 48,028$. The scaling exponent Eq.\ref{eq:beta} is computed using RG flow value, and gives $\beta \approx 1.81$ (c.f. \cite{rosillo2025entropy}) (black dashed). (b) bigram distribution for BPE-RG (solid blue), matrix BPE (orange circle), along with universal fixed point scaling  (black dashed). (c) entropy rate scales approximately linearly in $\log V$ over ranges we studied, motivating the ansatz Eq.\ref{eq:entropy_ansatz}. Insets in (a) and (b) show $f_{1}$ and $f_{2}$, resp., under matrix BPE for the different sources in (c), while pink circles show BPE applied to a string of English text.  }
\end{figure*}

\begin{widetext}

\begin{align}
D_{\Gamma}F-\partial_zF   =  &\lambda_{1}(y+1) F\!\left(x,y+1,z-\gamma_{1+y^{-1}}\right)  - \lambda_{1}(y) F +\lambda_2(x+1) F\!\left(x+1,y,z-\gamma_{1+x^{-1}}\right) - \lambda_{2}(x) F \label{eq:rg_1}\\
 &+\lambda_1(x+1)F(x+1,y,z-\gamma_{1+x^{-1}}) - \lambda_{1}(x) F(x,y,z+\gamma_{1-x^{-1}}) \label{eq:rg_2}\\
 & +\lambda_{2}(y+1) F\left(x, y+1, z - \gamma_{1 + y^{-1}}\right) - \lambda_{2}(y) F(x,y,z + \gamma_{1 - y^{-1}}) \label{eq:rg_3}\\
 & + \delta(x- 1) \int_{1}^{\infty} dx' \lambda_{2}(x') F(x', y, z + \gamma_{1/x'})+ \delta(y- 1) \int_{1}^{\infty} dy' \lambda_{1}(y') F(x, y', z + \gamma_{1/y'}),\label{eq:rg_4}
\end{align}
and the boundary layer at $z= \infty$ ($m = 0$):
\begin{align}
 D_{\Gamma} F_{0} 
 =&\lambda(x+1)F_0(x+1,y)
       +\lambda(y+1)F_0(x,y+1)
       -[\lambda(x)+\lambda(y)]F_0(x,y)
       +F(x+1,y+1,0)\\
       & + \delta(x - 1) \int dx' \lambda_{2}(x') F_{0}(x', y) + \delta(y - 1) \int dy' \lambda_{1}(y') F_{0}(x, y'),
\end{align}

\end{widetext}
where  $D_{\Gamma}f = \partial_\Gamma f+\partial_x(xf)+\partial_y(yf)$,  and $\gamma_{\xi} = \log (\xi)$. The first term on the RHS of \eqref{eq:rg_1} comes from the rescaling of bigrams via rules \eqref{eq:bpe_ax} and \eqref{eq:bpe_ya}. The terms in \eqref{eq:rg_2} and \eqref{eq:rg_3} come from updates of the joint histogram corresponding to bigrams of the form $xa$ and $ay$, for which the unigram count is updated ($n_{x(y)} \to n_{x(y)} +\Omega$ ) but the bigram count is unchanged. The delta sources at $x = 1$ and $y = 1$ in \eqref{eq:rg_4} correspond to the creation of a new token after a merge which has count exactly $\Omega$.

The unigram updates \eqref{eq:unigram} are especially simple, making it possible to write their flow equation without any necessary closure approximation, but still using some of the helper functions we introduced above. In the transformed variables, the unigram function \eqref{eq:unigram_tran} satisfies
\begin{align}
\partial_{\Gamma} f_{1} + \partial_{x} ( x f_{1}) =& \lambda(x + 1) f_{1}(x+1) - \lambda(x) f_{1}(x) \\
&+ \rho(\Gamma) \delta(x - 1),
\end{align}
 with $\rho(\Gamma) = e^{- \Gamma} \tilde\rho(e^{ - \Gamma})$, and $\tilde\rho$ introduced in \eqref{eq:drho}. This also follows up to order $1/V$ from the full BPE-RG upon marginalization \eqref{eq:unigram_tran}.

Finally, we have macroscopic flow equations for the vocabulary size $V$ and the compression rate $R$
\begin{align}
\partial_{\Gamma} V  = \rho(\Gamma), \quad  \partial_{\Gamma} R = -e^{ - \Gamma}\rho(\Gamma).\label{eq:V_R}
\end{align}

\paragraph{Universal Scaling Behavior}

Here we make an assumption about universal scaling motivated by numerical observations. The first observation concerns the merge participation rate functions $\lambda(x)$ in the unigram flow equation. Our numerical experiments show that this function is zero below some threshold greater than $x = 1$. This suggests an approximation to the unigram equation in an interval close to $x = 1$:
\begin{align}
\partial_{\Gamma} f_{1} + \partial_{x}(x f_{1}) \approx \rho(\Gamma) \delta(x - 1), \label{eq:unigram_transport}
\end{align}
This transport equation captures the fact that BPE creates a new token at every iteration with frequency $\Omega_{t}$, which creates a delta function source at $x = 1$. Integrating \eqref{eq:unigram_transport} gives
\begin{align}
f_{1}(x; \Gamma) = \frac{1}{x}\rho\left( \Gamma -  \log x\right) \Theta(x - 1).\label{eq:f1_sol}
\end{align}
To find $\rho$, we start with an empirical observation, shown in Fig. \ref{fig:numerics}(c), that the entropy rate defined in \eqref{eq:entropy_def} scales with vocabulary like 
\begin{align}
    h \sim b \left( \log V + c\right),\label{eq:entropy_ansatz}
\end{align} for constants $b$ and $c$ (c.f. \cite{rosillo2025entropy}). Defining $\alpha = h_{0}/b$,  the \eqref{eq:conservation_law} implies $R = \alpha/ (\log V +c)$, which also compares favorably to the phenomenological fits in \cite{tao2024scaling} up to $V \sim 10^{4}$.  Next, \eqref{eq:V_R} implies $\partial R/\partial V = -e^{ -\Gamma}$, which combined with the form of $R(V)$ found above gives an exact relation
\begin{align}
e^{- \Gamma} = \frac{\alpha}{ V ( \log V + c)^{2}}.
\end{align}

Taking the logarithm, differentiating with respect to $\log V$, and inverting gives the local scaling exponent for $V$,
\begin{align}
\eta(\Gamma) \equiv \frac{\partial \log V}{\partial \Gamma} = \left(1 + \frac{2}{(\log V+c)}\right)^{-1} .
\end{align}
Using \eqref{eq:V_R} gives $\rho = \eta V$. Replacing $\rho$ in \eqref{eq:f1_sol} with $\eta V$ and differentiating with respect to $\log x$ then gives the local scaling law for the unigram distribution for $x>1$:

\begin{align}
\beta \equiv -\frac{d \log f_{1}}{d \log x} =1 + \eta \approx 2 - \frac{2}{\log V}. \label{eq:beta}
\end{align}
Using \eqref{eq:entropy_ansatz}, this can also be written $\beta \approx  2 - 2 b/h$. Therefore, we get $f_{1} \sim x^{ - \beta}$ with a scaling exponent $\beta$ that flows slowly to a universal value for large vocabulary. The numerics in the Fig.~\ref{fig:numerics}a) show this to be a robust scaling law for up to two orders of magnitude in $x$, and for diverse initial sources, including English (Fig.~\ref{fig:numerics}a) inset).

\paragraph{Bigram distribution} The bigram distribution has more complicated structure. Marginalizing the RG flow equation Eqs. \eqref{eq:rg_1}-\eqref{eq:rg_4} over $x$ and $y$ gives

\begin{align}
    \left(\partial_{\Gamma} - \partial_{z}\right)f_{2} &= \int dy \lambda_{1}(y) \,\mathcal{S}_{1/y}^{z}\circ \left(\int dx F(x,y,z)\right)\nonumber\\
    &+ \int dx \lambda_{2}(x) \,\mathcal{S}_{1/x}^{z}\circ\left(\int dyF(x,y,z)\right), \label{eq:bigram_flow}
\end{align}
with the boundary condition $f_{2}(0) = \rho(\Gamma)$. We introduced here the splitting operator $\mathcal{S}_{\xi}^{z}$ which acts on the $z$ coordinate with transformations in terms of $\xi$ according to
\begin{align}
    \mathcal{S}_{\xi}^{z}\circ G( z) &=G(z + \gamma_{\xi}) + G(z + \gamma_{1-\xi}) -G(z),
\end{align}
where $\gamma_{\xi} = \log \xi$. For very small $z$, the splitting terms can be neglected and we recover a transport equation similar to the unigram case. This implies that a boundary layer forms close to the origin with $f_{2}(z) \sim \exp(\eta z)$. Outside of this boundary layer the splitting terms must be considered. First, we observe that $\mathcal{S}_{\xi}^{z} \circ \exp( z) = 0$, which means this scaling behavior is an exact fixed point of the bigram flow. We conjecture that the bulk of the bigram distribution reaches this fixed point at sufficiently late times (large $\Gamma$). In Fig.\ref{fig:numerics} (b), we show that numerics are consistent with the universal fixed point scaling over a large region of $m$ close to the cutoff frequency $\Omega$. Note that in original coordinates, this implies a bigram distribution $P(m) \sim m^{-2}$.

\paragraph{Numerical Integration of BPE-RG Equation}
The RG flow \eqref{eq:rg_1} - \eqref{eq:rg_4} requires a discretized histogram as initial data. For this, we run matrix BPE until $\Omega \le 0.5/V_{0}^{2}$, which puts the cutoff below the i.i.d. string reference of $1/V_{0}^{2}$. We use $V_{0} = 27$. The source data is one-step Markovian and generated by a stochastic matrix $T_{xy} = P(y|x)$ whose rows are each drawn from a uniform Dirichlet distribution. Proceeding from this initial data, we both solve the flow equation via numerical integration (solid blue) and continue matrix BPE (orange circles). The unigram or bigram distributions follow by marginalizing via \eqref{eq:unigram_tran} and \eqref{eq:bigram_tran}, respectively. Figs. \ref{fig:numerics}a) and b) show the numerical solutions to the kinetic equations for the joint density, and compares it to matrix BPE. In Fig. \ref{fig:numerics}c), we numerically test the scaling ansatz for the one-step entropy rate \eqref{eq:entropy_def} for different sources. In addition to a Dirichlet source, we consider one-step Markov process with a sparse but well-connected transition matrix (each row of the Markov matrix has four nonzero elements equal to $1/4$); dense transition matrix, in which each element of a row is uniformly drawn from a positive interval and normalized by the sum of the row; an i.i.d. source in which the transition probability $P(b\mid a) = P(b)$ is independent of the current symbol; finally, a sample of English (WikiText-2 \cite{merity2017pointer}). The inset of Fig.\ref{fig:numerics}a) show the outcome of matrix BPE applied to these different sources (solid lines), as well as string BPE applied to English text, and all compared to the scaling solution. Fig.\ref{fig:numerics}b) inset shows the bigram distribution for these sources, along with the universal fixed point scaling to guide the eye. 

\paragraph{Discussion}
In this work, we introduce a renormalization group equation describing byte-pair encoding, a widely used algorithm for learning tokens and compress text. With a series of justifiable approximations, we obtain a closed equation that can be numerically integrated, and which compares favorably to exact BPE. We also introduce {\it matrix BPE} which acts directly on transition matrices of Markov sources. Our formalism can be viewed as a large data limit, continuum approximation of BPE. This offers some obvious advantages over exactly running BPE. First, it gives us access to the effects of BPE on the underlying properties of the stochastic process that generated the initial data. Second, it allows us to study macroscopic variables at scale without us having to run BPE with larger datasets. Remarkably, our RG flow shows that BPE produces universal scaling behavior in the token frequency distribution close to the running cutoff value. We also observe such universal scaling at the edge of the bigram distribution. This behavior is a feature of BPE itself, and can be observed in random Markov processes as well as English text. At scale, we speculate that BPE will have the effect of standardizing the frequency statistics of the extremely diverse internet data used in LLM pretraining. This may arguably make learning ``spatial" correlations easier. Indeed, an interesting open question is how BPE influences long-range correlations in a dataset. 

A notable feature of BPE-RG is that it is a compression algorithm with an exact conservation law \eqref{eq:conservation_law}. Since any compression scheme will need to increase the entropy rate of sequences, we speculate that a simple explanation of the universal scaling laws might be that BPE is equivalent to entropy maximization subject to constraints, which was shown in \cite{visser2013zipf} to give rise to Zipfian scaling laws.

\vspace{20pt}

\noindent {\bf Acknowledgements} We thank Alex Alemi, Matt Day, and Kanishk Jain for helpful conversations during the development of this work. AI agents (claude, codex) were used extensively for numerical tests, mathematical derivations, and figure generation. AI was not used to write the paper, and all of the copious notes and analyses run by AI agents were filtered by the authors before entering the manuscript.

\bibliography{references.bib}

%merlin.mbs apsrev4-1.bst 2010-07-25 4.21a (PWD, AO, DPC) hacked
%Control: key (0)
%Control: author (8) initials jnrlst
%Control: editor formatted (1) identically to author
%Control: production of article title (-1) disabled
%Control: page (0) single
%Control: year (1) truncated
%Control: production of eprint (0) enabled
\begin{thebibliography}{26}%
\makeatletter
\providecommand \@ifxundefined [1]{%
 \@ifx{#1\undefined}
}%
\providecommand \@ifnum [1]{%
 \ifnum #1\expandafter \@firstoftwo
 \else \expandafter \@secondoftwo
 \fi
}%
\providecommand \@ifx [1]{%
 \ifx #1\expandafter \@firstoftwo
 \else \expandafter \@secondoftwo
 \fi
}%
\providecommand \natexlab [1]{#1}%
\providecommand \enquote  [1]{``#1''}%
\providecommand \bibnamefont  [1]{#1}%
\providecommand \bibfnamefont [1]{#1}%
\providecommand \citenamefont [1]{#1}%
\providecommand \href@noop [0]{\@secondoftwo}%
\providecommand \href [0]{\begingroup \@sanitize@url \@href}%
\providecommand \@href[1]{\@@startlink{#1}\@@href}%
\providecommand \@@href[1]{\endgroup#1\@@endlink}%
\providecommand \@sanitize@url [0]{\catcode `\\12\catcode `\$12\catcode
  `\&12\catcode `\#12\catcode `\^12\catcode `\_12\catcode `\%12\relax}%
\providecommand \@@startlink[1]{}%
\providecommand \@@endlink[0]{}%
\providecommand \url  [0]{\begingroup\@sanitize@url \@url }%
\providecommand \@url [1]{\endgroup\@href {#1}{\urlprefix }}%
\providecommand \urlprefix  [0]{URL }%
\providecommand \Eprint [0]{\href }%
\providecommand \doibase [0]{http://dx.doi.org/}%
\providecommand \selectlanguage [0]{\@gobble}%
\providecommand \bibinfo  [0]{\@secondoftwo}%
\providecommand \bibfield  [0]{\@secondoftwo}%
\providecommand \translation [1]{[#1]}%
\providecommand \BibitemOpen [0]{}%
\providecommand \bibitemStop [0]{}%
\providecommand \bibitemNoStop [0]{.\EOS\space}%
\providecommand \EOS [0]{\spacefactor3000\relax}%
\providecommand \BibitemShut  [1]{\csname bibitem#1\endcsname}%
\let\auto@bib@innerbib\@empty
%</preamble>
\bibitem [{\citenamefont {Cover}\ and\ \citenamefont
  {Thomas}(1991)}]{cover1991elements}%
  \BibitemOpen
  \bibfield  {author} {\bibinfo {author} {\bibfnamefont {T.~M.}\ \bibnamefont
  {Cover}}\ and\ \bibinfo {author} {\bibfnamefont {J.~A.}\ \bibnamefont
  {Thomas}},\ }\href@noop {} {\emph {\bibinfo {title} {Elements of information
  theory}}},\ Vol.~\bibinfo {volume} {2}\ (\bibinfo  {publisher} {Wiley, New
  York},\ \bibinfo {year} {1991})\BibitemShut {NoStop}%
\bibitem [{\citenamefont {Gage}(1994)}]{Gage1994}%
  \BibitemOpen
  \bibfield  {author} {\bibinfo {author} {\bibfnamefont {P.}~\bibnamefont
  {Gage}},\ }\href@noop {} {\bibfield  {journal} {\bibinfo  {journal} {The C
  Users Journal}\ }\textbf {\bibinfo {volume} {12}},\ \bibinfo {pages} {23}
  (\bibinfo {year} {1994})}\BibitemShut {NoStop}%
\bibitem [{\citenamefont {Sennrich}\ \emph {et~al.}(2016)\citenamefont
  {Sennrich}, \citenamefont {Haddow},\ and\ \citenamefont
  {Birch}}]{Sennrich2016}%
  \BibitemOpen
  \bibfield  {author} {\bibinfo {author} {\bibfnamefont {R.}~\bibnamefont
  {Sennrich}}, \bibinfo {author} {\bibfnamefont {B.}~\bibnamefont {Haddow}}, \
  and\ \bibinfo {author} {\bibfnamefont {A.}~\bibnamefont {Birch}},\ }in\ \href
  {\doibase 10.18653/v1/P16-1162} {\emph {\bibinfo {booktitle} {Proceedings of
  the 54th Annual Meeting of the Association for Computational Linguistics
  (Volume 1: Long Papers)}}}\ (\bibinfo {year} {2016})\ pp.\ \bibinfo {pages}
  {1715--1725}\BibitemShut {NoStop}%
\bibitem [{\citenamefont {Radford}\ \emph {et~al.}(2019)\citenamefont
  {Radford}, \citenamefont {Wu}, \citenamefont {Child}, \citenamefont {Luan},
  \citenamefont {Amodei},\ and\ \citenamefont {Sutskever}}]{Radford2019}%
  \BibitemOpen
  \bibfield  {author} {\bibinfo {author} {\bibfnamefont {A.}~\bibnamefont
  {Radford}}, \bibinfo {author} {\bibfnamefont {J.}~\bibnamefont {Wu}},
  \bibinfo {author} {\bibfnamefont {R.}~\bibnamefont {Child}}, \bibinfo
  {author} {\bibfnamefont {D.}~\bibnamefont {Luan}}, \bibinfo {author}
  {\bibfnamefont {D.}~\bibnamefont {Amodei}}, \ and\ \bibinfo {author}
  {\bibfnamefont {I.}~\bibnamefont {Sutskever}},\ }\href@noop {} {\emph
  {\bibinfo {title} {Language models are unsupervised multitask learners}}},\
  \bibinfo {type} {Tech. Rep.}\ (\bibinfo  {institution} {OpenAI},\ \bibinfo
  {year} {2019})\BibitemShut {NoStop}%
\bibitem [{\citenamefont {Kudo}\ and\ \citenamefont
  {Richardson}(2018)}]{KudoRichardson2018}%
  \BibitemOpen
  \bibfield  {author} {\bibinfo {author} {\bibfnamefont {T.}~\bibnamefont
  {Kudo}}\ and\ \bibinfo {author} {\bibfnamefont {J.}~\bibnamefont
  {Richardson}},\ }in\ \href {\doibase 10.18653/v1/D18-2012} {\emph {\bibinfo
  {booktitle} {Proceedings of the 2018 Conference on Empirical Methods in
  Natural Language Processing: System Demonstrations}}}\ (\bibinfo {year}
  {2018})\ pp.\ \bibinfo {pages} {66--71}\BibitemShut {NoStop}%
\bibitem [{\citenamefont {Mielke}\ \emph {et~al.}(2021)\citenamefont {Mielke},
  \citenamefont {Alyafeai}, \citenamefont {Salesky}, \citenamefont {Raffel},
  \citenamefont {Dey}, \citenamefont {Gall{\'e}}, \citenamefont {Raja},
  \citenamefont {Si}, \citenamefont {Lee}, \citenamefont {Sagot},\ and\
  \citenamefont {Tan}}]{Mielke2021}%
  \BibitemOpen
  \bibfield  {author} {\bibinfo {author} {\bibfnamefont {S.~J.}\ \bibnamefont
  {Mielke}}, \bibinfo {author} {\bibfnamefont {Z.}~\bibnamefont {Alyafeai}},
  \bibinfo {author} {\bibfnamefont {E.}~\bibnamefont {Salesky}}, \bibinfo
  {author} {\bibfnamefont {C.}~\bibnamefont {Raffel}}, \bibinfo {author}
  {\bibfnamefont {M.}~\bibnamefont {Dey}}, \bibinfo {author} {\bibfnamefont
  {M.}~\bibnamefont {Gall{\'e}}}, \bibinfo {author} {\bibfnamefont
  {A.}~\bibnamefont {Raja}}, \bibinfo {author} {\bibfnamefont {C.}~\bibnamefont
  {Si}}, \bibinfo {author} {\bibfnamefont {W.~Y.}\ \bibnamefont {Lee}},
  \bibinfo {author} {\bibfnamefont {B.}~\bibnamefont {Sagot}}, \ and\ \bibinfo
  {author} {\bibfnamefont {S.}~\bibnamefont {Tan}},\ }\href@noop {} {\enquote
  {\bibinfo {title} {Between words and characters: a brief history of
  open-vocabulary modeling and tokenization in {NLP}},}\ } (\bibinfo {year}
  {2021}),\ \Eprint {http://arxiv.org/abs/2112.10508} {arXiv:2112.10508}
  \BibitemShut {NoStop}%
\bibitem [{\citenamefont {Bostrom}\ and\ \citenamefont
  {Durrett}(2020)}]{BostromDurrett2020}%
  \BibitemOpen
  \bibfield  {author} {\bibinfo {author} {\bibfnamefont {K.}~\bibnamefont
  {Bostrom}}\ and\ \bibinfo {author} {\bibfnamefont {G.}~\bibnamefont
  {Durrett}},\ }in\ \href {\doibase 10.18653/v1/2020.findings-emnlp.414} {\emph
  {\bibinfo {booktitle} {Findings of the Association for Computational
  Linguistics: EMNLP 2020}}}\ (\bibinfo {year} {2020})\ pp.\ \bibinfo {pages}
  {4617--4624}\BibitemShut {NoStop}%
\bibitem [{\citenamefont {Dasgupta}\ and\ \citenamefont
  {Ma}(1980)}]{DasguptaMa1980}%
  \BibitemOpen
  \bibfield  {author} {\bibinfo {author} {\bibfnamefont {C.}~\bibnamefont
  {Dasgupta}}\ and\ \bibinfo {author} {\bibfnamefont {S.-k.}\ \bibnamefont
  {Ma}},\ }\href {\doibase 10.1103/PhysRevB.22.1305} {\bibfield  {journal}
  {\bibinfo  {journal} {Physical Review B}\ }\textbf {\bibinfo {volume} {22}},\
  \bibinfo {pages} {1305} (\bibinfo {year} {1980})}\BibitemShut {NoStop}%
\bibitem [{\citenamefont {Fisher}(1992)}]{Fisher1992}%
  \BibitemOpen
  \bibfield  {author} {\bibinfo {author} {\bibfnamefont {D.~S.}\ \bibnamefont
  {Fisher}},\ }\href {\doibase 10.1103/PhysRevLett.69.534} {\bibfield
  {journal} {\bibinfo  {journal} {Physical Review Letters}\ }\textbf {\bibinfo
  {volume} {69}},\ \bibinfo {pages} {534} (\bibinfo {year} {1992})}\BibitemShut
  {NoStop}%
\bibitem [{\citenamefont {Phuong}\ and\ \citenamefont
  {Hutter}(2022)}]{phuong2022formal}%
  \BibitemOpen
  \bibfield  {author} {\bibinfo {author} {\bibfnamefont {M.}~\bibnamefont
  {Phuong}}\ and\ \bibinfo {author} {\bibfnamefont {M.}~\bibnamefont
  {Hutter}},\ }\href@noop {} {\bibfield  {journal} {\bibinfo  {journal} {arXiv
  preprint arXiv:2207.09238}\ } (\bibinfo {year} {2022})}\BibitemShut {NoStop}%
\bibitem [{\citenamefont {Ebeling}\ and\ \citenamefont
  {Jim{\'e}nez-Monta{\~n}o}(1980)}]{EbelingJimenezMontano1980}%
  \BibitemOpen
  \bibfield  {author} {\bibinfo {author} {\bibfnamefont {W.}~\bibnamefont
  {Ebeling}}\ and\ \bibinfo {author} {\bibfnamefont {M.~A.}\ \bibnamefont
  {Jim{\'e}nez-Monta{\~n}o}},\ }\href {\doibase 10.1016/0025-5564(80)90004-8}
  {\bibfield  {journal} {\bibinfo  {journal} {Mathematical Biosciences}\
  }\textbf {\bibinfo {volume} {52}},\ \bibinfo {pages} {53} (\bibinfo {year}
  {1980})}\BibitemShut {NoStop}%
\bibitem [{\citenamefont {Jim{\'e}nez-Monta{\~n}o}(1984)}]{JimenezMontano1984}%
  \BibitemOpen
  \bibfield  {author} {\bibinfo {author} {\bibfnamefont {M.~A.}\ \bibnamefont
  {Jim{\'e}nez-Monta{\~n}o}},\ }\href {\doibase 10.1007/BF02459508} {\bibfield
  {journal} {\bibinfo  {journal} {Bulletin of Mathematical Biology}\ }\textbf
  {\bibinfo {volume} {46}},\ \bibinfo {pages} {641} (\bibinfo {year}
  {1984})}\BibitemShut {NoStop}%
\bibitem [{\citenamefont {Grassberger}(2002)}]{Grassberger2002}%
  \BibitemOpen
  \bibfield  {author} {\bibinfo {author} {\bibfnamefont {P.}~\bibnamefont
  {Grassberger}},\ }\href@noop {} {\bibfield  {journal} {\bibinfo  {journal}
  {arXiv:physics/0207023}\ } (\bibinfo {year} {2002})}\BibitemShut {NoStop}%
\bibitem [{\citenamefont {Benedetto}\ \emph {et~al.}(2006)\citenamefont
  {Benedetto}, \citenamefont {Caglioti},\ and\ \citenamefont
  {Gabrielli}}]{BCG}%
  \BibitemOpen
  \bibfield  {author} {\bibinfo {author} {\bibfnamefont {D.}~\bibnamefont
  {Benedetto}}, \bibinfo {author} {\bibfnamefont {E.}~\bibnamefont {Caglioti}},
  \ and\ \bibinfo {author} {\bibfnamefont {D.}~\bibnamefont {Gabrielli}},\
  }\href {\doibase 10.1088/1742-5468/2006/09/P09011} {\bibfield  {journal}
  {\bibinfo  {journal} {Journal of Statistical Mechanics: Theory and
  Experiment}\ }\textbf {\bibinfo {volume} {2006}},\ \bibinfo {pages} {P09011}
  (\bibinfo {year} {2006})},\ \Eprint {http://arxiv.org/abs/cond-mat/0607749}
  {arXiv:cond-mat/0607749} \BibitemShut {NoStop}%
\bibitem [{\citenamefont {Benedetto}\ \emph {et~al.}(2010)\citenamefont
  {Benedetto}, \citenamefont {Caglioti}, \citenamefont {Cristadoro},\ and\
  \citenamefont {Degli~Esposti}}]{BenedettoCaglioti2010}%
  \BibitemOpen
  \bibfield  {author} {\bibinfo {author} {\bibfnamefont {D.}~\bibnamefont
  {Benedetto}}, \bibinfo {author} {\bibfnamefont {E.}~\bibnamefont {Caglioti}},
  \bibinfo {author} {\bibfnamefont {G.}~\bibnamefont {Cristadoro}}, \ and\
  \bibinfo {author} {\bibfnamefont {M.}~\bibnamefont {Degli~Esposti}},\ }\href
  {\doibase 10.1088/1742-5468/2010/09/P09010} {\bibfield  {journal} {\bibinfo
  {journal} {Journal of Statistical Mechanics: Theory and Experiment}\ }\textbf
  {\bibinfo {volume} {2010}},\ \bibinfo {pages} {P09010} (\bibinfo {year}
  {2010})},\ \Eprint {http://arxiv.org/abs/1007.3384} {arXiv:1007.3384}
  \BibitemShut {NoStop}%
\bibitem [{\citenamefont {Benedetto}\ \emph {et~al.}(2002)\citenamefont
  {Benedetto}, \citenamefont {Caglioti},\ and\ \citenamefont
  {Loreto}}]{BenedettoCagliotiLoreto2002}%
  \BibitemOpen
  \bibfield  {author} {\bibinfo {author} {\bibfnamefont {D.}~\bibnamefont
  {Benedetto}}, \bibinfo {author} {\bibfnamefont {E.}~\bibnamefont {Caglioti}},
  \ and\ \bibinfo {author} {\bibfnamefont {V.}~\bibnamefont {Loreto}},\ }\href
  {\doibase 10.1103/PhysRevLett.88.048702} {\bibfield  {journal} {\bibinfo
  {journal} {Physical Review Letters}\ }\textbf {\bibinfo {volume} {88}},\
  \bibinfo {pages} {048702} (\bibinfo {year} {2002})}\BibitemShut {NoStop}%
\bibitem [{\citenamefont {Calcagnile}\ \emph {et~al.}(2010)\citenamefont
  {Calcagnile}, \citenamefont {Galatolo},\ and\ \citenamefont
  {Menconi}}]{Calcagnile2010}%
  \BibitemOpen
  \bibfield  {author} {\bibinfo {author} {\bibfnamefont {L.~M.}\ \bibnamefont
  {Calcagnile}}, \bibinfo {author} {\bibfnamefont {S.}~\bibnamefont
  {Galatolo}}, \ and\ \bibinfo {author} {\bibfnamefont {G.}~\bibnamefont
  {Menconi}},\ }\href {\doibase 10.1007/s00332-010-9071-0} {\bibfield
  {journal} {\bibinfo  {journal} {Journal of Nonlinear Science}\ }\textbf
  {\bibinfo {volume} {20}},\ \bibinfo {pages} {723} (\bibinfo {year} {2010})},\
  \Eprint {http://arxiv.org/abs/0809.1342} {arXiv:0809.1342} \BibitemShut
  {NoStop}%
\bibitem [{\citenamefont {Kozma}\ and\ \citenamefont
  {Voderholzer}(2024)}]{kozma2024theoretical}%
  \BibitemOpen
  \bibfield  {author} {\bibinfo {author} {\bibfnamefont {L.}~\bibnamefont
  {Kozma}}\ and\ \bibinfo {author} {\bibfnamefont {J.}~\bibnamefont
  {Voderholzer}},\ }\href@noop {} {\bibfield  {journal} {\bibinfo  {journal}
  {arXiv preprint arXiv:2411.08671}\ } (\bibinfo {year} {2024})}\BibitemShut
  {NoStop}%
\bibitem [{\citenamefont {He}\ \emph {et~al.}(2025)\citenamefont {He},
  \citenamefont {Zeng},\ and\ \citenamefont {Jiang}}]{he2025pre}%
  \BibitemOpen
  \bibfield  {author} {\bibinfo {author} {\bibfnamefont {Y.}~\bibnamefont
  {He}}, \bibinfo {author} {\bibfnamefont {Q.}~\bibnamefont {Zeng}}, \ and\
  \bibinfo {author} {\bibfnamefont {M.}~\bibnamefont {Jiang}},\ }in\ \href@noop
  {} {\emph {\bibinfo {booktitle} {Proceedings of the 2025 Conference on
  Empirical Methods in Natural Language Processing}}}\ (\bibinfo {year}
  {2025})\ pp.\ \bibinfo {pages} {27997--28009}\BibitemShut {NoStop}%
\bibitem [{\citenamefont {Berman}\ and\ \citenamefont
  {Stapleton}(2026)}]{berman2026path}%
  \BibitemOpen
  \bibfield  {author} {\bibinfo {author} {\bibfnamefont {D.~S.}\ \bibnamefont
  {Berman}}\ and\ \bibinfo {author} {\bibfnamefont {A.~G.}\ \bibnamefont
  {Stapleton}},\ }\href@noop {} {\bibfield  {journal} {\bibinfo  {journal}
  {arXiv preprint arXiv:2601.03368}\ } (\bibinfo {year} {2026})}\BibitemShut
  {NoStop}%
\bibitem [{\citenamefont {Avalos}\ and\ \citenamefont {Can}()}]{avalosTBA}%
  \BibitemOpen
  \bibfield  {author} {\bibinfo {author} {\bibfnamefont {R.}~\bibnamefont
  {Avalos}}\ and\ \bibinfo {author} {\bibfnamefont {T.}~\bibnamefont {Can}},\
  }\href@noop {} {\bibinfo  {journal} {(in preparation)}\ }\BibitemShut
  {NoStop}%
\bibitem [{\citenamefont {Igl{\'o}i}\ and\ \citenamefont
  {Monthus}(2018)}]{igloi2018strong}%
  \BibitemOpen
\bibfield  {journal} {  }\bibfield  {author} {\bibinfo {author} {\bibfnamefont
  {F.}~\bibnamefont {Igl{\'o}i}}\ and\ \bibinfo {author} {\bibfnamefont
  {C.}~\bibnamefont {Monthus}},\ }\href@noop {} {\bibfield  {journal} {\bibinfo
   {journal} {The European Physical Journal B}\ }\textbf {\bibinfo {volume}
  {91}},\ \bibinfo {pages} {290} (\bibinfo {year} {2018})}\BibitemShut
  {NoStop}%
\bibitem [{\citenamefont {Rosillo-Rodes}\ \emph {et~al.}(2025)\citenamefont
  {Rosillo-Rodes}, \citenamefont {San~Miguel},\ and\ \citenamefont
  {S{\'a}nchez}}]{rosillo2025entropy}%
  \BibitemOpen
  \bibfield  {author} {\bibinfo {author} {\bibfnamefont {P.}~\bibnamefont
  {Rosillo-Rodes}}, \bibinfo {author} {\bibfnamefont {M.}~\bibnamefont
  {San~Miguel}}, \ and\ \bibinfo {author} {\bibfnamefont {D.}~\bibnamefont
  {S{\'a}nchez}},\ }\href@noop {} {\bibfield  {journal} {\bibinfo  {journal}
  {Physical Review Research}\ }\textbf {\bibinfo {volume} {7}},\ \bibinfo
  {pages} {033054} (\bibinfo {year} {2025})}\BibitemShut {NoStop}%
\bibitem [{\citenamefont {Tao}\ \emph {et~al.}(2024)\citenamefont {Tao},
  \citenamefont {Liu}, \citenamefont {Dou}, \citenamefont {Muennighoff},
  \citenamefont {Wan}, \citenamefont {Luo}, \citenamefont {Lin},\ and\
  \citenamefont {Wong}}]{tao2024scaling}%
  \BibitemOpen
  \bibfield  {author} {\bibinfo {author} {\bibfnamefont {C.}~\bibnamefont
  {Tao}}, \bibinfo {author} {\bibfnamefont {Q.}~\bibnamefont {Liu}}, \bibinfo
  {author} {\bibfnamefont {L.}~\bibnamefont {Dou}}, \bibinfo {author}
  {\bibfnamefont {N.}~\bibnamefont {Muennighoff}}, \bibinfo {author}
  {\bibfnamefont {Z.}~\bibnamefont {Wan}}, \bibinfo {author} {\bibfnamefont
  {P.}~\bibnamefont {Luo}}, \bibinfo {author} {\bibfnamefont {M.}~\bibnamefont
  {Lin}}, \ and\ \bibinfo {author} {\bibfnamefont {N.}~\bibnamefont {Wong}},\
  }\href@noop {} {\bibfield  {journal} {\bibinfo  {journal} {Advances in Neural
  Information Processing Systems}\ }\textbf {\bibinfo {volume} {37}},\ \bibinfo
  {pages} {114147} (\bibinfo {year} {2024})}\BibitemShut {NoStop}%
\bibitem [{\citenamefont {Merity}\ \emph {et~al.}(2017)\citenamefont {Merity},
  \citenamefont {Xiong}, \citenamefont {Bradbury},\ and\ \citenamefont
  {Socher}}]{merity2017pointer}%
  \BibitemOpen
  \bibfield  {author} {\bibinfo {author} {\bibfnamefont {S.}~\bibnamefont
  {Merity}}, \bibinfo {author} {\bibfnamefont {C.}~\bibnamefont {Xiong}},
  \bibinfo {author} {\bibfnamefont {J.}~\bibnamefont {Bradbury}}, \ and\
  \bibinfo {author} {\bibfnamefont {R.}~\bibnamefont {Socher}},\ }in\
  \href@noop {} {\emph {\bibinfo {booktitle} {International Conference on
  Learning Representations (ICLR)}}}\ (\bibinfo {year} {2017})\ \bibinfo {note}
  {arXiv:1609.07843}\BibitemShut {NoStop}%
\bibitem [{\citenamefont {Visser}(2013)}]{visser2013zipf}%
  \BibitemOpen
  \bibfield  {author} {\bibinfo {author} {\bibfnamefont {M.}~\bibnamefont
  {Visser}},\ }\href@noop {} {\bibfield  {journal} {\bibinfo  {journal} {New
  Journal of Physics}\ }\textbf {\bibinfo {volume} {15}},\ \bibinfo {pages}
  {043021} (\bibinfo {year} {2013})}\BibitemShut {NoStop}%
\end{thebibliography}%

\appendix

\begin{widetext}

\section{Derivation of the BPE-RG Flow Equation}

Here we sketch the derivation of the kinetic equation \eqref{eq:rg_1}- \eqref{eq:rg_4}, with a more thorough treatment reserved for an upcoming paper \cite{avalosTBA}. The basic object we start with is the joint count histogram, defined in \eqref{eq:C}. We drop the algorithm time index below. Let us define the tuple $\sigma_{ab} = (n_{a}, n_{b}, n_{ab})$. A single BPE step will merge two tokens, with the left token denoted $x$ and the right token denoted $y$, to create a new token, denoted $z$, and update the set of tuples $\sigma_{ab} \to \sigma_{ab}'$. The joint histogram will similarly be updated according to

\begin{align}
\hat{\mathcal{C}}' &= \hat{\mathcal{C}} + \sum_{a,b \in \mathcal{V}} \hat{K}_{ab}  + \sum_{a \in \mathcal{V}} \hat{K}_{a}, \label{eq:Cupdate_exact}\\
\hat{K}_{ab} &= \delta(\sigma - \sigma_{ab}') - \delta(\sigma - \sigma_{ab}), \quad \hat{K}_{a} = \delta(\sigma - \sigma_{az}) + \left(1 - \delta_{az}\right)\delta(\sigma - \sigma_{Za}).
\end{align}

There is a large set of $\sigma_{ab}$ that change in a general way. These correspond to the two light blue columns and rows, as well as the orange hatched column and row illustrated in Fig.\ref{fig:bpe-matrix}. Under the one-step Markov assumption, these transformation rules are

\begin{align}
\sigma_{ax}' &= \left(n_{a}, n_{x} - \Omega, (1 - q_{x}) n_{ax}\right), \quad a \notin \{ x, y\} ,\label{eq:sigma_ax}\\
\sigma_{y a}' & = \left(n_{y}-\Omega, n_{a}, (1 - q_{y}) n_{ya}\right), \quad a \notin \{ x, y\},\\
\sigma_{xa}' &= \left(n_{x} - \Omega, n_{a},  n_{xa}\right), \quad a \notin \{ x, y\},\\
\sigma_{ay}' & = \left(n_{a}, n_{y} - \Omega, n_{ay}\right), \quad a \notin \{ x, y\},\\
\sigma_{az}' &= \left( n_{a}, \Omega, q_{x} n_{ax}\right), \quad a \notin \{ x, y\},\\
\sigma_{za}' &= \left( \Omega, n_{a},q_{y} n_{ya}\right), \quad a \notin \{ x, y\},
\end{align}
where $q_{x} = \Omega/n_{x}$ and $q_{y} = \Omega/n_{y}$. There are also a small number of idiosyncratic updates. These appear as the dark blue and orange squares in Fig.\ref{fig:bpe-matrix}. These are summarized in a submatrix of bigram counts $n_{ab}'$ for $a,b\in \{x, y, z\}$:

\begin{table}[h]
\centering
\[
\begin{array}{c|ccc}
 &x&y&z\\ \hline
x&(1-q_x)n_{xx}&0&q_xn_{xx}\\
y&(1-q_x)(1-q_y)n_{yx}&(1-q_y)n_{yy}&q_x(1-q_y)n_{yx}\\
z&q_y(1-q_x)n_{yx}&q_y n_{yy}&q_x q_y n_{yx}
\end{array} \]\caption{Idiosyncratic matrix BPE updates} \label{table:xyz}
\end{table}

Finally, we also have the update rules for the unigram counts 

\begin{align}
n_{x}' = n_{x} - \Omega, \quad n_{y}' = n_{y} - \Omega, \quad n_{z}' = \Omega.
\end{align}

The kinetic equation we write includes an important closure relation that we now discuss using the first contribution to the RHS of \eqref{eq:Cupdate_exact}. We define $\hat{I}_{ax} = \sum_{a \notin \{x,y\}} \hat{K}_{ax}$. Then using the exact update \eqref{eq:sigma_ax}, we get

\begin{align}
\hat{I}_{ax}(u, v, m) &=\delta(v - n_{x} +\Omega) \sum_{a \notin \{ x, y\}}  \delta(u - n_{a}) \delta(m - (1 - q_{x}) n_{ax}) - \delta(v - n_{x}) \sum_{a \notin \{x, y\}}  \delta(u - n_{a}) \delta(m - n_{ax}).\label{eq:Iax}
\end{align}
Upon taking the expected value over the source distribution, we are faced with the problem of determining the distribution of the tuples $(n_{a}, n_{ax})$ conditioned on two facts: 1) the count of the right pair $x$ is $n_{x}$, and 2) the right member of the pair was involved in a merge, so that $n_{xy} = \max_{a,b} n_{ab}$. Our assumption amounts to ignoring fact (2). If we do this, the conditional probability is obtained from

\begin{align}
P(u, m| v) = \frac{P(u, v, m)}{P(v)} = \frac{1}{V} \frac{\mathcal{C}(u,v,m)}{\hat{c}_{1}(v)}.
\end{align}
 
 This allows us to evaluate $I_{ax} = \mathbb{E}\left[\hat{I}_{ax}\right]$ as
 
\begin{align}
I_{ax}(u, v, m) & = \frac{1}{c_{1}(n_{x})} \left[ \delta(v - n_{x} + \Omega)\frac{1}{1- q_{x}} \mathcal{C}\left( u, n_{x} ,\frac{m}{1 - q_{x}} \right) -  \delta(v - n_{x} ) \mathcal{C}\left( u, n_{x}, m \right) \right] .
\end{align}
Similarly defining $\hat{I}_{ya} = \sum_{a \notin \{x,y\}} \hat{K}_{ya}$, $\hat{I}_{xa} = \sum_{a \notin \{x,y\}} \hat{K}_{xa}$, $\hat{I}_{ay} = \sum_{a \notin \{x,y\}} \hat{K}_{ay}$, and $I_{z} = \sum_{a \notin \{x, y\}} \hat{K}_{a}$, after applying the closure relation and taking expectation value, we get
\begin{align}
I_{ya}(u, v, m) & = \frac{1}{c_{1}(n_{y})} \left[ \delta(u - n_{y} + \Omega)\frac{1}{1- q_{y}} \mathcal{C}\left( n_{y},v \frac{m}{1 - q_{y}} \right) -  \delta(u - n_{y} ) \mathcal{C}\left( n_{y},v, m \right) \right], \\
I_{z}(u,v,m) & =  \delta(v - \Omega) \frac{\mathcal{C}(u, n_{x}, m/q_{x}) }{q_{x} c_{1}(n_{x})} +  \delta(u - \Omega)\frac{\mathcal{C}(n_{y}, v, m/q_{y}) }{q_{y} c_{1}(n_{y})} .
\end{align}
There are two remaining interaction kernels corresponding to the row $n_{xa}$ and the column $n_{a y}$ which contain the maximal element $\Omega$. In order to make the typicality assumption here, we assume the following. Removing the extremal element, we assume the remaining bigrams in the $n_{xa}$ row are distributed like a typical column with total count $n_{x}$. However, with the extremal element removed, the remaining terms sum to 
\begin{align}
\sum_{a \ne y} n_{xa} = n_{x} - \Omega.
\end{align}
To recover the correct normalization, we rescale each element uniformly $n_{xa}' = n_{xa}/(1 - q_{x})$. This way we recover the correct sum rule. In this case, the typicality argument implies

\begin{align}
I_{xa}(u,v,m) & = \left[ \delta(u - n_{x} +\Omega) - \delta(u - n_{x})\right] \frac{\mathcal{C}(n_{x}, v, m/(1 - q_{x}))}{(1 - q_{x})c_{1}(n_{x})},\\
I_{ay}(u,v,m) & = \left[ \delta(v - n_{y} +\Omega) - \delta(v - n_{y})\right] \frac{\mathcal{C}(u, n_{y}, m/(1 - q_{y}))}{(1 - q_{y})c_{1}(n_{y})}.\\
\end{align}
We neglect all of the idiosyncratic terms, except for those that account for token creation:

\begin{align}
R(u, v, m) = \delta(u - n_{x} + \Omega) \delta(v - n_{y} + \Omega) \delta(m) - \delta(u - n_{x}) \delta(v - n_{y} ) \delta(m - \Omega).
\end{align}

The last ingredient is averaging these interaction kernels over $(n_{x}, n_{y})$. To do this, we assume simply that there is a merge shell in which tokens within $d \Omega$ of the cutoff are involved in a merge. The joint histogram of tokens in this merge shell is given by $\mathcal{C}(n_{x}, n_{y} , m = \Omega; \Omega)$. Finally, we work in the continuum limit in which $\mathcal{C}' - \mathcal{C} = - d \Omega \partial_{\Omega} \mathcal{C}$, and after substituting in all of the interaction kernels and averaging over $n_{x}, n_{y}$ we get

\begin{align}
-\partial_{\Omega} \mathcal{C} = &\int dn_{x} dn_{y} \mathcal{C}(n_{x}, n_{y}, m = \Omega, \Omega) \mathcal{K}(u, v, m\mid n_{x}, n_{y}, \Omega)  = \mathcal{F} + \mathcal{R}, \label{eq:rg0_1}\\
\mathcal{F}&=  \left(1 + \frac{\Omega}{ v} \right) \Lambda_{1}(v +\Omega) \mathcal{C}(u, v + \Omega,  \left(1 + \frac{\Omega}{v}\right) m )  - \Lambda_{1}(v) \mathcal{C}(u, v, m)\\
& +\left(1 + \frac{\Omega}{u }\right) \Lambda_{2}(u+\Omega) \mathcal{C}(u+\Omega, v, (1 + \Omega/u) m)  - \Lambda_{2}(u) \mathcal{C}(u,v,m) \\
& + \left(1 + \frac{\Omega}{u}\right) \Lambda_{1}(u+\Omega)\mathcal{C} \left(u+\Omega, v, (1 + \Omega/u) m \right) -\frac{1}{1 - \Omega/u}\Lambda_{1}(u)\mathcal{C} \left(u, v, m/(1 - \Omega/u)  \right)\\
& +  \left(1 + \frac{\Omega}{v}\right)  \Lambda_{2}(v+\Omega) \mathcal{C}(u, v + \Omega, (1 + \Omega/v) m )- \frac{1}{1- \Omega/v}  \Lambda_{2}(v) \mathcal{C}(u, v ,  m/(1 - \Omega/v) )  \\
& + \delta(v - \Omega) \int dn_{x} \frac{n_{x}}{\Omega}  \Lambda_{1}(n_{x}) \mathcal{C}(u, n_{x} , \frac{m}{\Omega} n_{x})  + \delta(u - \Omega) \int  dn_{y}  \frac{n_{y} }{\Omega}  \Lambda_{2}(n_{y}) \mathcal{C}(n_{y}, v, (m/\Omega) n_{y}),  \\
\mathcal{R}& =  \delta(m)\mathcal{C}(u + \Omega, v + \Omega, \Omega)  - \delta(m - \Omega)\mathcal{C}(u, v, \Omega) \label{eq:rg0_2}
\end{align}
where we've used Eq.\eqref{eq:lambda1} and \eqref{eq:lambda2}. Here $\mathcal{C}(u,v,\Omega) = \lim_{m \to \Omega^{-}} \mathcal{C}(u,v,m)$ is the limit from below. We offer also a direct definition of $\Lambda_{1}(u)$:
\begin{align}
\Lambda_{1}(u) = \frac{\#\{ a | n_{a} = u \quad {\rm and \,}\quad \exists b \, s.t.\,  B_{ab} \in [ \Omega - d\Omega, \Omega] \}   }{\#\{ a | n_{a} = u \} },
\end{align}
and similarly with $\Lambda_{2}$. In words, it tells us, of all the tokens which occur with frequency $u$, what is the fraction which are merged within a shell around $\Omega$.

A direct consequence of the BPE update rules is that there will be a delta functional source at $m = 0$ (each merge destroys {\it at least} one bigram forever), and has a finite support up to $m = \Omega$. Therefore, we decompose the joint histogram into a boundary layer $\mathcal{C}_{0}$ and a bulk $\mathcal{C}_{b}$, via 
\begin{align}
\mathcal{C}(u,v,m) = \mathcal{C}_{0}(u,v) \delta(m) + \mathcal{C}_{b}(u,v,m) \Theta(\Omega - m).
\end{align}

With this decomposition, we get 

\begin{align}
    - \frac{\partial \mathcal{C}_{b}(u,v, m)}{\partial \Omega} = \mathcal{F},
\end{align}
and using $\Lambda(u) = \Lambda_{1}(u) + \Lambda_{2}(u)$. Define

\begin{align}
    - \frac{\partial \mathcal{C}_{0}(u,v; \Omega)}{\partial \Omega} 
& = \Lambda(v+\Omega) \mathcal{C}_{0}(u,v+\Omega) + \Lambda(u+\Omega) \mathcal{C}_{0}(u+\Omega,v) - \left(\Lambda(u) + \Lambda(v)\right) \mathcal{C}_{0}(u,v)  + \mathcal{C}_{b}(u+ \Omega, v + \Omega, \Omega)\nonumber\\
& + \delta(u- \Omega) \int du' \Lambda_{2}(u') \mathcal{C}_{0}(u', v) +  \delta(v- \Omega) \int dv' \Lambda_{1}(v') \mathcal{C}_{0}(u,v') .
\end{align}

By using $c_{1}(u) = \frac{1}{V} \int dv dm \mathcal{C}(u,v,m)$, we recover the unigram equation up to $O(1/V)$. Under the variable transformation 
\begin{align}
x = u/\Omega, \quad y = v/\Omega, \quad z = \log (\Omega/m) , \quad \Gamma = -\log \Omega
\end{align}

and defining the joint histogram $F(x,y,z)$ via $F(x, y, z; \Gamma)dx dy dz = \mathcal{C}\left( u, v, m; \Omega\right) du dv dm$, we wind up with \eqref{eq:F_def} and \eqref{eq:F0_def}. Substituting this into \eqref{eq:rg0_1}-\eqref{eq:rg0_2} gives the result in the main text \eqref{eq:rg_1}-\eqref{eq:rg_4}.

\section{Bigram Flow}

Marginalizing \eqref{eq:rg_1}-\eqref{eq:rg_4} with respect to $x$ and $y$ gives

\begin{align}
\left(\partial_{\Gamma} - \partial_{z} \right)f_{2} &= \int dy dx \lambda_{1}(y+1) F\!\left(x,y+1,z-\gamma_{1+1/y}\right)  - \int dy dx \lambda_{1}(y) F\\
& +\int dx dy \lambda_2(x+1) F\!\left(x+1,y,z-\gamma_{1+1/x}\right) - \int dx dy  \lambda_{2}(x) F\\
 &+\int dx dy \lambda_1(x+1)F(x+1,y,z-\gamma_{1+1/x}) - \int dx dy \lambda_{1}(x) F(x,y,z+\gamma_{1-1/x})\\
 &+\int dx dy \lambda_2(y+1)F(x,y+1,z-\gamma_{1+1/y}) - \int dx dy \lambda_{2}(y) F(x,y,z+\gamma_{1-1/y})\\
 & + \int dy  \int_{1}^{\infty} dx' \lambda_{2}(x') F(x', y, z + \gamma_{1/x'})\\
 & + \int dx \int_{1}^{\infty} dy' \lambda_{1}(y') F(x, y', z +\gamma_{1/y'}).
\end{align}
Under a change of variables $y \to y + 1$

\begin{align}
    \int dy dx \lambda_{1}(y+1) F\!\left(x,y+1,z-\gamma_{1+1/y}\right) = \int_{0}^{\infty} dx \int_{0}^{\infty}dy \lambda_{1}(y) F(x, y, z + \gamma_{1 - 1/y}),
\end{align}
where we used the relation
\begin{align}
    \gamma_{1 + 1/(y-1)} = \log\left(1 + \frac{1}{y - 1}\right) = \log\left( \frac{y}{y-1}\right) = - \log \left(1 - 1/y\right) = -\gamma_{1 - 1/y},
\end{align}

and the fact that $\lambda_{1}(y) = 0$ for $y<1$ to extend the limits of integration. This will give

\begin{align}
\left(\partial_{\Gamma} - \partial_{z} \right)f_{2} &= \int dy dx \lambda_{1}(y) \left( F\!\left(x,y,z+\gamma_{1-1/y}\right) +F(x, y, z +\gamma_{1/y}) -  F \right) \\
& +\int dx dy \lambda_2(x) \left(F\!\left(x,y,z+\gamma_{1-1/x}\right) +F(x, y, z + \gamma_{1/x})-  F \right)\\
\end{align}
Which, upon using the splitting operator, reproduces the equation \eqref{eq:bigram_flow} in the main text.

\end{widetext}
\end{document}